# Context-aware battery lifetime prediction across heterogeneous aging scenarios

Peiheng Lai[1, †], Chenhang Zheng[1,†], Hao Wu[1], Hao Cheng[1], Mingyu Luo[2], Ting Wang[3], Bing Li[4], Viktor Korzhikov-Vlakh[5], Xiaohe Song[6], Kay Chen Tan[7, *], Minggang Zeng[8, *], Ming Yang[1,9, *]

[1] Department of Physics and Material, The Hong Kong Polytechnic University, Kowloon, Hong Kong SAR, China

[2] Photonics Research Institute, Department of Electrical and Electronic Engineering, The Hong Kong Polytechnic University, Kowloon, Hong Kong SAR, China

[3] College of Materials and Chemistry & Chemical Engineering, the College of Nuclear Technology and Automation Engineering, Applied Nuclear Technology in Geosciences Key Laboratory of Sichuan Province, Chengdu University of Technology, Chengdu 610059, China

[4] Harbin Institute of Technology, School of Chemistry and Chemical Engineering, Harbin, 150001 China

[5] Institute of Chemistry, Saint-Petersburg State University, 198504 St. Petersburg, Russia

[6] Shenzhen Eacomp Technology Co., Ltd., Shenzhen 518000, China

[7] Department of Data Science and Artificial Intelligence, The Hong Kong Polytechnic University, Kowloon, Hong Kong SAR, China

[8] Institute of Advanced Intelligence and Computing (IAIC), Agency for Science, Technology and Research (A*STAR), 1 Fusionopolis Way, Connexis, Singapore 138632, Republic of Singapore

[9] Research Institute for Artificial Intelligence of Things, The Hong Kong Polytechnic University, Kowloon, Hong Kong SAR, China

Corresponding Author Email: kevin.m.yang@polyu.edu.hk (Ming Yang), Zeng_Minggang@a-star.edu.sg (Minggang Zeng), kaychen.tan@polyu.edu.hk (Kay Chen Tan)

[†] The authors contributed equally.

# Abstract

Accurate early prediction of lithium-ion battery lifetime is essential for accelerating cell development yet remains challenging across heterogeneous aging conditions. Variations in battery chemistry, operating temperature, and voltage window affect how early electrochemical signals relate to cycle life, making it difficult for existing data-driven models to simultaneously achieve high accuracy, low-data stability and computational scalability. Here, we present MetaLife, a context-aware framework that encodes these physical and operational conditions as metadata, with explicit residual correction to a base estimator built from early degradation spectra and statistical priors. This framework enables a robust prediction across diverse battery conditions with improved accuracy and efficiency. Validated on 707 cells from eight public datasets across multiple prediction scenarios, MetaLife achieves an overall MAPE of 14.9%, outperforming the state-of-the-art model (16.1%) with stronger low-data stability. Furthermore, metadata encoding scales input features linearly with training cells rather than quadratically as in the existing models, cutting the training time from hours to a minute. This scalability makes pooled pretraining across hundreds of cells practical, effectively reducing prediction error when transferring to new battery systems with limited training data and cycles. Overall, MetaLife establishes an accurate, scalable foundation for early lifetime assessment, lowering experimental burdens across emerging battery technologies.

# Introduction

In recent years, lithium-ion batteries (LIBs) have been widely adopted in electric vehicles, grid storage, portable electronics and many other fields, owing to their high energy density, long cycle capability and mature manufacturability[1–4]. However, battery performance gradually deteriorates during the repeated cycling process, reducing its reliability and functionalities across these applications. Hence, battery lifetime is a critical property in practice, which is conventionally defined by the cycle number until the state of health (SOH) reaches 80%[5]. Direct lifetime assessment for a newly developed battery remains highly time-consuming and experimentally demanding, as cells often undergo hundreds to thousands of cycles over months or even years before reaching end of life[6,7]. Accurate early-cycle prediction of battery lifetime across diverse degradation scenarios is thus essential before substantial capacity fade occurs.

Abundant studies have shown that early electrochemical signals contain informative signatures for battery lifetime prediction[8,9]. In particular, cycle-to-cycle capacity-voltage differences ($\Delta Q(V)$) have become widely used inputs for data-driven lifetime prediction[10] and SOH estimation[11–14], as early-cycle $Q(V)$ curve variations reveal changes in accessible capacity and electrode behavior before pronounced capacity loss emerges. Accordingly, increasingly sophisticated deep-learning (DL) models have been developed to improve early prediction accuracy[15–20]. Practical battery datasets frequently encompass heterogeneous aging conditions, where variations in operating temperature and voltage window affect how early-cycle signals map to cycle life. Models that rely solely on single-cell electrochemical curves project signals from distinct aging regimes into a unified feature space, which can entangle degradation signatures and fail to produce accurate prediction. To address this heterogeneity, BatLiNet[21] introduced pairwise inter-cell electrochemical signal differencing alongside intra-cell features, achieving strong robustness across diverse aging conditions. Nevertheless, capturing condition differences implicitly through pairwise cell comparisons incurs growing computational cost as data scale, and remains challenging under scarce training data or cross-system transfer.

Here, we introduce MetaLife, a context-aware framework for early battery lifetime prediction across heterogeneous aging scenarios. MetaLife organizes early-life information into three complementary inputs: 1) an intra-cell degradation spectrum capturing dense early-cycle electrochemical variations, 2) statistical priors providing compact, low-dimensional summaries of early-cycle capacity-voltage behavior, and 3) contextual metadata encoding battery chemistry and operational conditions. Rather than relying on inter-cell pairing, MetaLife employs a lightweight metadata encoder to apply explicit physical-context residual correction to a base lifetime estimator, decoupling electrochemical signatures across aging regimes with low computational cost.

We evaluate MetaLife on 707 battery cells from eight public datasets spanning 14 temperature and voltage window subgroups. Across varying training data fractions and early cycle windows, MetaLife achieves comparable or higher prediction accuracy than the state-of-the-art model BatLiNet while cutting training time by two orders of magnitude. This efficiency in turn makes external-source pretraining across hundreds of existing cells practical for improving low-data accuracy (**Figure 1**).

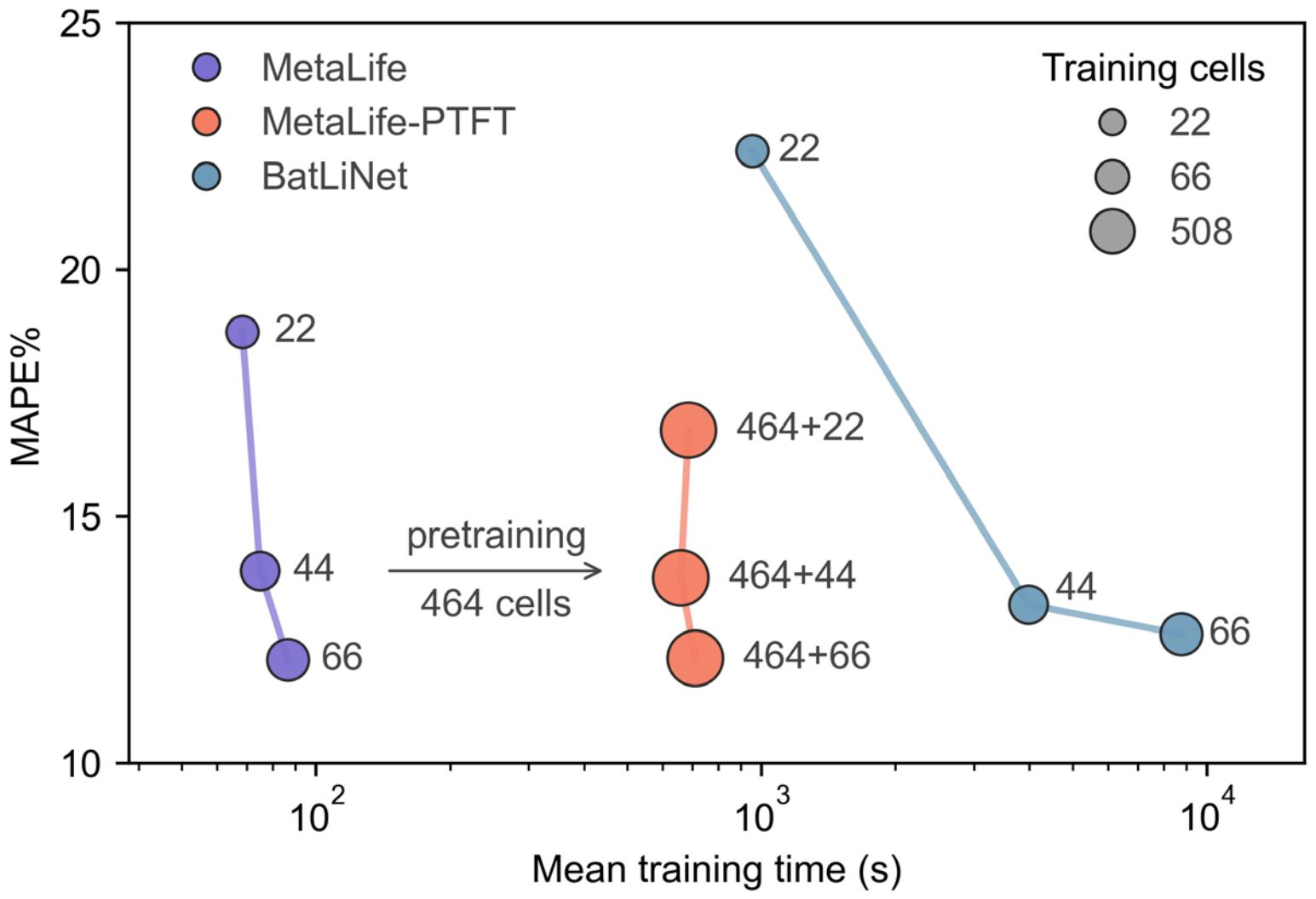

**Figure 1. Accuracy and computational scaling across training scenarios and models.** Testing MAPE versus mean training time for MetaLife, pretrained and fine-tuned MetaLife (MetaLife-PTFT) and BatLiNet. Marker area and labels indicate the number of training cells, while connecting lines trace performance as training data increase. MetaLife achieves high predictive accuracy and reduces the training time considerably.

# Results

**Figure 2** illustrates the MetaLife framework and evaluation protocol. For each battery cell, MetaLife integrates three complementary inputs: an early-cycle degradation spectrum $\mathcal{S}$, statistical priors $\mathcal{P}$ and contextual metadata $\mathcal{M}$ (**Figure 2a**). The degradation spectrum is constructed from electrochemical curve differences between multiple early target cycles (from cycle 20 to 100 at intervals of 10 cycles) and a fixed reference at cycle 10 (see Methods). The statistical priors summarize early capacity-voltage variations into compact scalar descriptors, such as spectral mean and variance (see **Supplementary Note 1**). In parallel, contextual metadata encodes physical and operational attributes of the cell, namely electrode material, operating temperature, voltage window, and nominal capacity. As shown in **Figure 2b**, $\mathcal{S}$ and $\mathcal{P}$ are processed by separate spectrum and prior encoders into latent embeddings $Z_{\mathcal{S}}$ and $Z_{\mathcal{P}}$, which are fused to produce a base lifetime prediction. Concurrently, a meta encoder maps $\mathcal{M}$ into $Z_{\mathcal{M}}$ and generates a residual meta correction term, yielding the final lifetime prediction $\hat{y} = y_{\text{base}} + y_{\text{meta}}$. This meta correction allows the model to interpret similar electrochemical spectra differently across distinct operating conditions, accounting for aging heterogeneity (architectural details in **Supplementary Note 2**). For direct comparison with conventional spectral methods that rely solely on electrochemical curves, we also define the SpectrumNN (SNN) by isolating the spectrum branch of MetaLife to predict lifetime directly from $\mathcal{S}$ without statistical priors or contextual metadata, which serves as a direct baseline for quantifying the gains brought by statistical priors and contextual metadata under heterogeneous aging conditions.

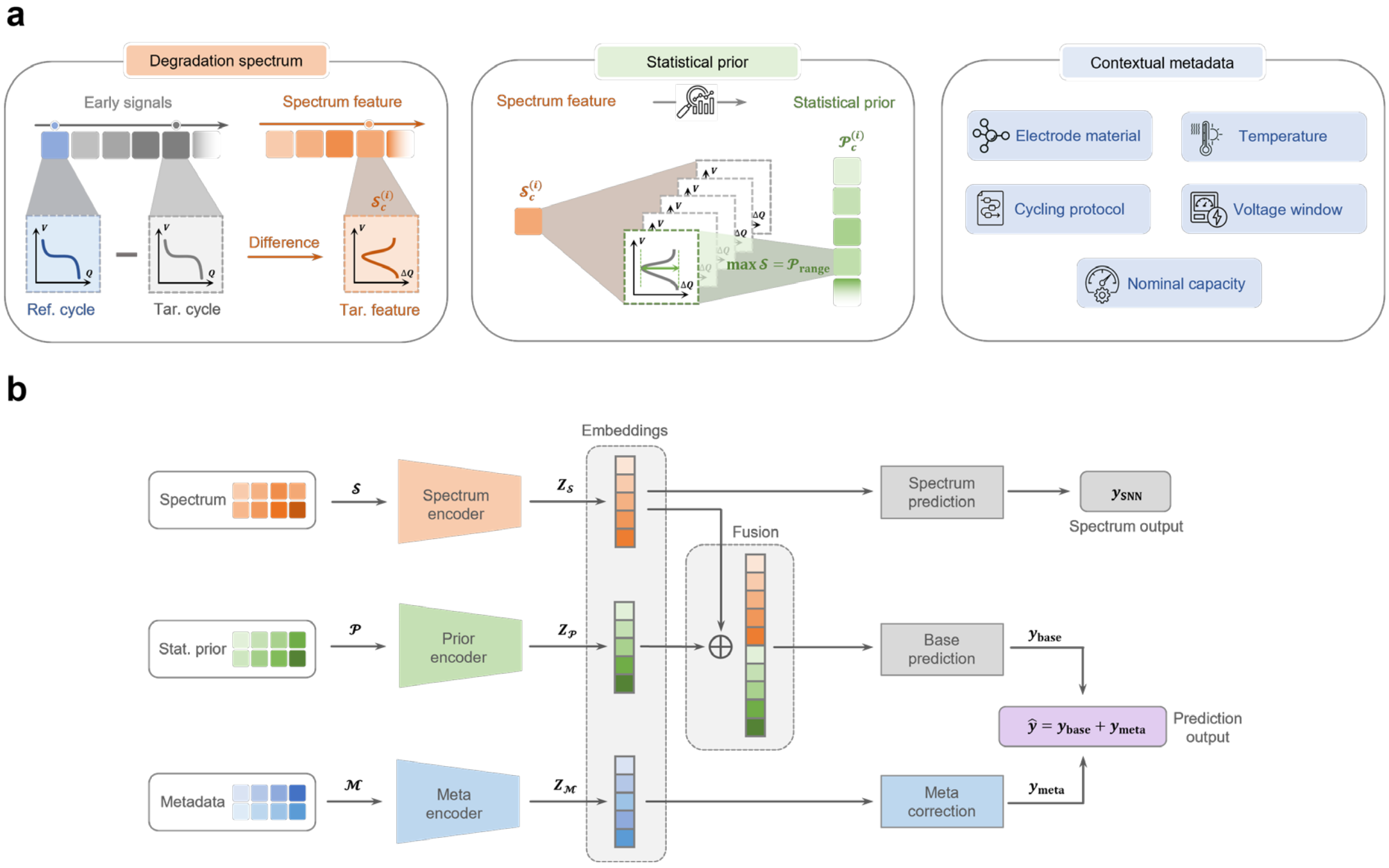

**Figure 2. MetaLife framework and evaluation scenarios.** **a**, Schematic of the three complementary inputs: degradation spectrum $\mathcal{S}$, statistical priors $\mathcal{P}$ and contextual metadata $\mathcal{M}$. **b**, MetaLife architectures. Spectrum and prior embeddings are fused into a base estimator refined by meta correction, while the isolated spectrum branch forms the SNN baseline.

## Heterogeneous aging battery datasets

We evaluate MetaLife on 707 battery cells compiled from eight public datasets: MICH[22], XJTU[14], TONGJI[23], SDU[24], STAN[25], RWTH[26], MATR[10] and HUST[27], spanning cycle lives from 103 to 2,680 cycles (see details in **Supplementary Note 3**). Based on operating temperature and voltage window, which are the primary experimental factors governing battery aging, these eight datasets are further resolved into 14 subgroups (**Figure 3a** and **Supplementary Note 4**). Four datasets (MICH, XJTU, TONGJI and SDU) contain two to three distinct subgroups whose lifetime distributions visibly shift with temperature or voltage range, whereas others operate under a single temperature and voltage window condition. Reflecting practical deployment, models are trained and evaluated within each individual dataset. Specifically, cells within each subgroup are partitioned independently into training and test subsets and then recombined at the dataset level, ensuring that all operating conditions are proportionally represented in both training and evaluation.

Notably, broad cycle-life variations also persist within individual subgroups, which arise primarily from diverse cycling protocols. However, MetaLife does not explicitly encode specific cycling protocols into the model for two reasons. First, protocol configurations are highly discrete and dataset-specific, offering limited generalizability as static inputs. Secondly, their electrochemical effects on aging are already captured in the early-cycle voltage-capacity signals.

**Figure 2b** characterizes the cross-cycle linearity of early electrochemical features across cycles 20 to 100. For each cell, we select six representative features consisting of the first two scalar principal components of the degradation spectrum $\mathcal{S}$ and the first four statistical priors ($\mathcal{P}_{\text{variance}}$, $\mathcal{P}_{\text{mean}}$, $\mathcal{P}_{\text{range}}$ and SOH) and compute the linear coefficient of determination $R^2$ across cycles for each feature, yielding 4,242 $R^2$ values (707 cells $\times$ 6 features). As illustrated in the inset figure, each individual $R^2$ in the cumulative distribution function (CDF) distribution originates from a linear fit of one feature over early cycles for a single cell, exemplified by the statistical prior $\mathcal{P}_{\text{mean}}$ achieving $R^2 = 0.980$ of a STAN battery cell. Across the full distribution, early features exhibit strong cross-cycle linearity, with 75% of all feature patterns exceeding $R^2 = 0.925$, a median $R^2 = 0.966$, and an upper quartile reaching $R^2 = 0.984$. This pronounced linearity indicates that early degradation signals primarily capture consistent proportional trends rather than complex sequential dynamics. In line with this behavior, our subsequent trainings show that moderately reducing the observed cycles only slightly affects prediction accuracy. This provides direct support for shortening experimental testing windows with minimal performance loss in practice. Accordingly, MetaLife extracts early features at 10-cycle intervals to reduce input redundancy and improve computational efficiency. All compared models use the same sparse cycle inputs for a fair comparison.

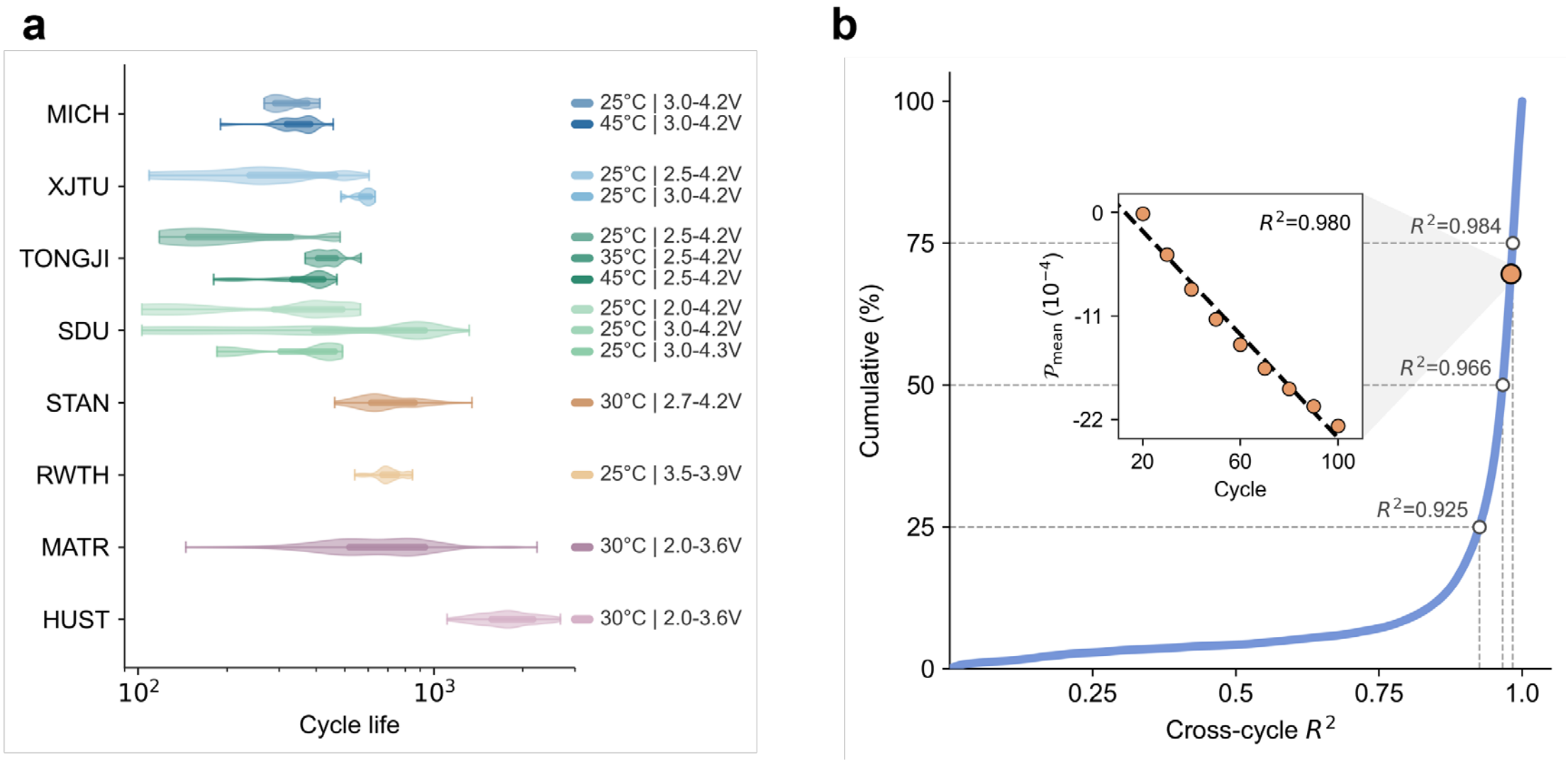

**Figure 3. Heterogeneous battery datasets and early feature linearity.** **a**, Cycle life distributions of 707 cells across eight public datasets, subdivided into 14 subgroups by operating temperature and voltage window. **b**, Cumulative distribution function of cross-cycle linearity $R^2$ across cycles 20 to 100 for six representative early features across all cells. White markers represent the 25th, 50th and 75th percentiles, and the inset illustrates the derivation of a single $R^2$ value (orange markers) from the cross-cycle linear fit (dashed line) of $\mathcal{P}_{\text{mean}}$ ($R^2 = 0.980$).

## MetaLife performance across data and cycle regimes

To evaluate MetaLife under realistic deployment constraints, we systematically assess prediction performance across varying training data fractions and early-cycle windows. Varying the training percentage across 75%, 50% and 25% (denoted by D75, D50 and D25) and the maximum observed cycle across 100, 60 and 20 (denoted by C100, C60 and C20) forms nine evaluation scenarios. For instance, D75-C100 denotes the standard baseline using 75% training data with observations up to early 100 cycles. All evaluations are performed on a fixed 25% test set, with reported MAPE values averaged across all test cells over five random partition trials.

MetaLife achieves an overall MAPE of 14.9% across all evaluation scenarios, outperforming both BatLiNet (16.1%) and SNN (21.0%) (**Figure 4a**). Under the standard training setting (D75), it consistently achieves lower error than BatLiNet across all cycle windows. It is noteworthy that BatLiNet becomes less stable under scarce training data (D25), with its error rising from 19.5% at C20 to 25.9% at C100 as more cycles are applied for training. In contrast, MetaLife effectively leverages the additional cycle information, lowering its error from 23.2% at C20 to a steady 16.5% at C60 and C100. When fewer training cells are available, longer cycle sequences likely amplify risk of overfitting in inter-cell differencing.

Shortening the observation window from C100 to C60 has minimal impact on MetaLife, raising error by just 1.2%, 1.3% and 0% (in MAPE) at D75, D50 and D25, respectively. This stability translates the cross-cycle linearity in **Figure 3b** into practical value that early cycling tests can be reduced by at least 40% with minimal loss in accuracy. Accuracy drops more noticeably at C20, where relying on a single difference between cycles 10 and 20 leaves predictions more sensitive to early-cycle fluctuations. Even under this tight window, MetaLife only raise MAPE% by 4.1% from full cycle windows at D75.

Dataset-level comparisons at D75-C100 highlight how explicit context conditioning and pairwise differencing respond to different dataset characteristics (**Figure 4b**). While MetaLife surpasses spectrumNN across all eight benchmarks, direct comparison with BatLiNet reveals complementary strengths. When lifetime variation stems from shifts in physical context, such as operating temperature differences in TONGJI and MICH, MetaLife directly learns these condition-dependent effects through metadata encoding and performs favorably. Conversely, on single-context datasets where operating conditions remain uniform and variation arises mainly from subtle cell-to-cell differences, such as RWTH and STAN, BatLiNet retains a slight edge by comparing pairwise differences.

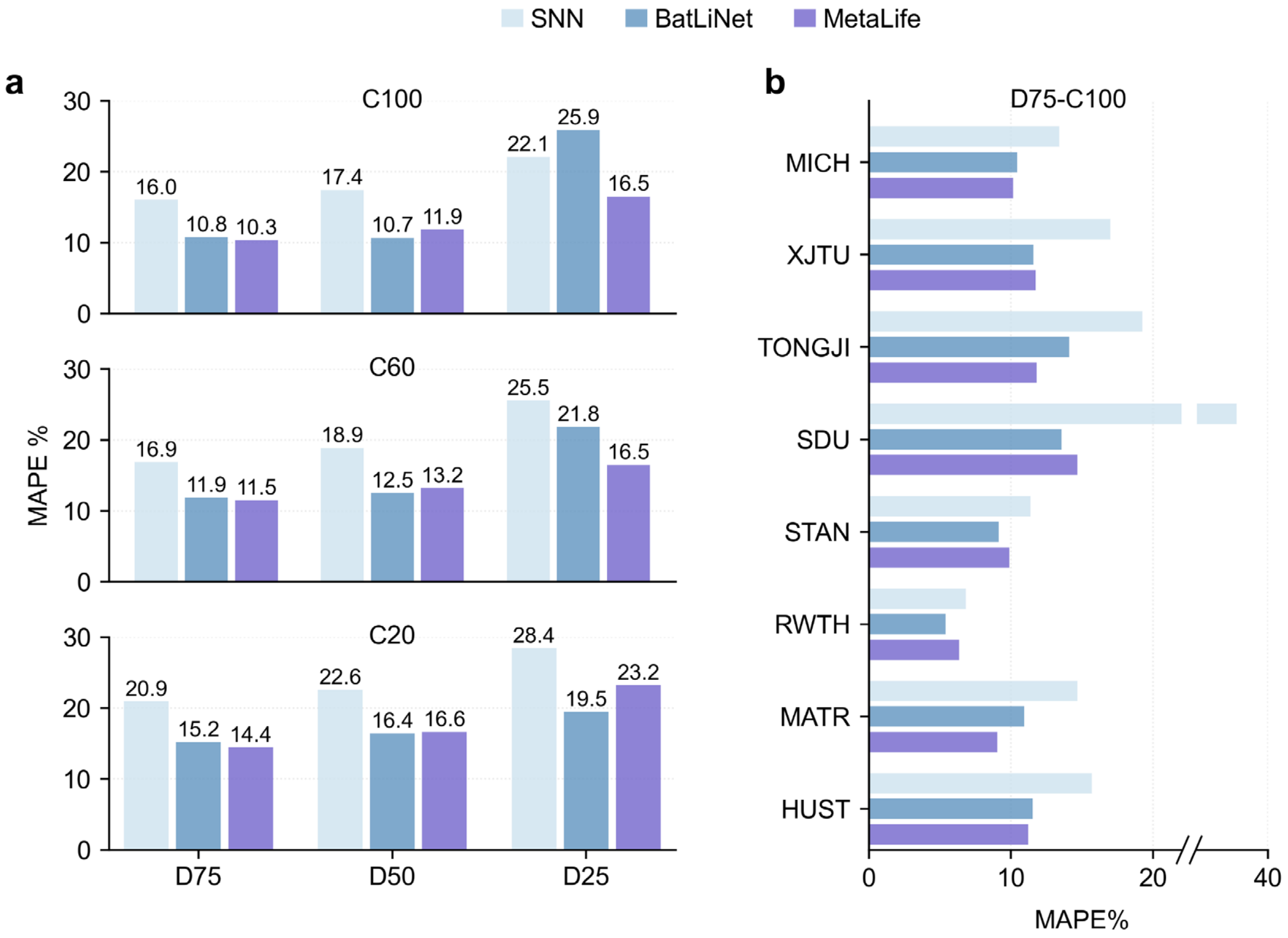

**Figure 4. Benchmark performance of MetaLife, BatLiNet and SNN. a**, Mean test MAPE over five random splits across nine evaluation settings combining three training percentages (D75, D50 and D25) and three maximum observed cycles (C100, C60 and C20), with bold values indicating the lowest error. **b**, MAPE comparison across the eight individual datasets under the D75-C100 baseline.

## Transfer learning to new battery systems

In practice, experimental samples from a newly developed battery system are often limited to train deep learning models from scratch[28]. Transfer learning addresses this constraint by pretraining a source model on existing datasets spanning diverse aging conditions to learn general degradation patterns, and then adapting it using a small number of target cells[21,29,30]. This strategy reduces both the experimental burden and time cost required to establish accurate lifetime prediction for a new battery system. On the other hand, practical adoption of transfer learning also depends on collecting diverse existing battery datasets and keeping multi-source pretraining computationally efficient as the source corpus expands. Enabled by MetaLife’s linear scaling with sample size, we evaluate cross-dataset transfer under a leave-one-out protocol. The transfer learning held out each dataset in turn as the unseen target while pretraining exclusively on the training subsets of the remaining source datasets (with all fixed test sets excluded), followed by fine-tuning on the target training samples.

Across all nine evaluation scenarios, pretrained and fine-tuned MetaLife (MetaLife-PTFT) further reduces overall MAPE from 14.9% to 14.2%, compared with 16.1% for BatLiNet (**Figure 5a**). Consistent with expectation, the benefits of transfer learning mainly concentrate under scarce training data or observation windows, where target samples alone lack sufficient information to constrain the mapping from early signals to lifetime. Across all C20 regimes, MetaLife-PTFT outperforms both standalone MetaLife and BatLiNet. The largest pretraining gain occurs in the most challenging setting (D25-C20), where MetaLife-PTFT lowers MAPE from 23.2% to 19.2%. Under such constraints, general degradation patterns learned from source datasets help stabilize predictions against sparse sampling and early-cycle noise. Conversely, once target cells and observed cycles are abundant, models already capture aging behavior, and pretraining yields comparable accuracy as minor cross-system mismatches offset the benefit of source priors.

To examine adaptation under extreme data scarcity, we further tested few-shot scenarios with labeled target cells only $k = 2(3)$ to 16 (**Figure 5b**). Across all cycle windows, both transfer strategies outperform training with target samples (Support-only). This gain confirms that pretrained representations generalize to unseen battery systems. More importantly, lightweight affine calibration (Affine) consistently achieves lower error than full fine-tuning (PTFT) in this ultra-low-data regime. With so few cells, full parameter updates introduce excessive degrees of freedom, so the model tends to overfit and distort pretrained features. By contrast, Affine freezes most of the backbone and applies regularized linear calibration in log-lifetime space (see Methods). This restricted update preserves the learned feature geometry and corrects scale shifts between source and target domains. As the support size grows, Affine rapidly narrows the gap to standalone D25 training. By $k = 16$, it approaches or exceeds D25 accuracy across all cycle windows while remaining below the average D25 cell budget. Together, these results outline a staged workflow for newly developed batteries: lightweight calibration supports initial screening, and full fine-tuning can follow once sufficient aging data accumulate.

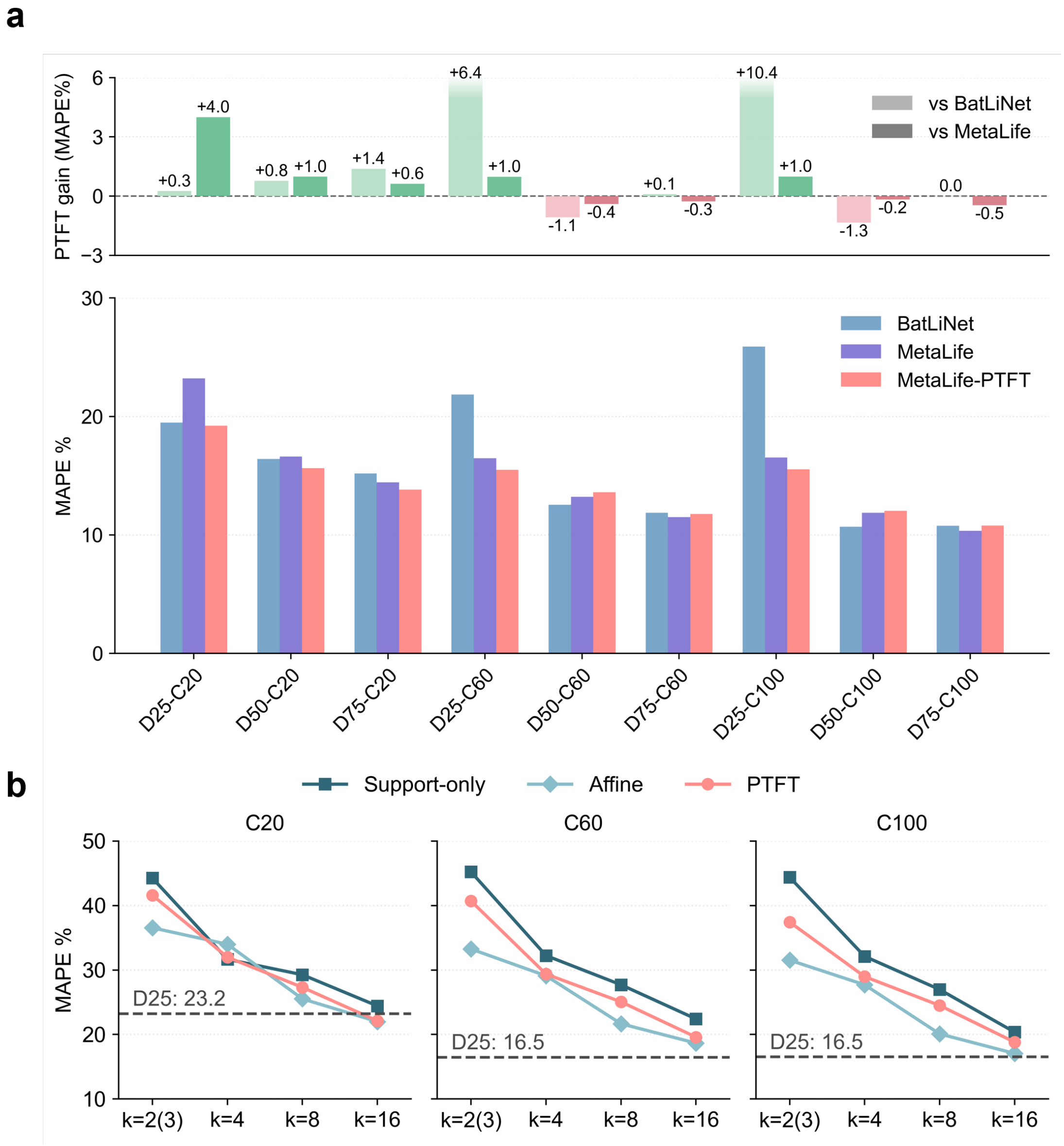

**Figure 5. Transfer learning performance on new battery systems. a**, MAPE comparison among BatLiNet, standalone MetaLife and pretrained MetaLife with fine-tuning (MetaLife-PTFT) across all nine evaluation settings (bottom), together with the corresponding MAPE gains of MetaLife-PTFT over BatLiNet and standalone MetaLife (top). **b**, MAPE as a function of target support size ($k = 2(3)$ to $16$ cells, where 3 cells are used for datasets with three subgroups to ensure at least one support cell per subgroup) across observation cycles, comparing support-only training, PTFT and affine calibration against standalone MetaLife at D25 (dashed lines).

## Computational efficiency

Beyond prediction accuracy, **Figure 1** highlights a pronounced gap in computational efficiency between explicit metadata conditioning and inter-cell differencing. All efficiency benchmarks were conducted on a single Nvidia RTX 3060 GPU. Averaged across cycle windows, MetaLife completes single-dataset training in under $10^2$ seconds across all data fractions. MetaLife framework exhibits weakly sublinear training-time scaling with the number of training cells with simple explicit metadata and 10-cycle sparse sampling. By contrast, BatLiNet climbs steeply from nearly $10^3$ seconds at D25 (average 22 cells per dataset) to nearly $10^4$ seconds at D75 (average 66 cells per dataset). Because pairwise inter-cell differencing generates $N(N-1)/2$ feature pairs from $N$ training cells, BatLiNet follows a $\mathcal{O}(N^2)$ computational complexity ($R^2 = 1.000$). Notably, this overhead occurs even BatLiNet was evaluated with the same sparse cycle inputs and dense cycle-by-cycle inputs would make training substantially more expensive. This scaling contrast directly determines the feasibility of transfer learning by large-scale pretraining. MetaLife-PTFT completes pooled pretraining (averaging 464 source cells) and target fine-tuning in under $10^3$ seconds across all scenarios. However, extrapolating BatLiNet’s scaling to the transfer scale ($N = 508$, corresponding to 464 source cells plus 44 target cells) yields an estimate approaching $10^6$ seconds (roughly 10 days) of mean training time (**Supplementary Note 5**). MetaLife hence keeps external-source pretraining practical and scales readily as experimental battery datasets continue to grow.

## Discussion

Recent progress in battery lifetime prediction has relied heavily on redundant inputs and sophisticated model designs. However, accuracy gains from architectural complexity alone are becoming marginal, as remaining errors are largely limited by data quality, experimental noise, and intrinsic variability. At this stage, internal-source transfer learning offers a more practical route to real world performance, provided that multi-source pretraining remains efficient as public datasets grow. Identifying the most informative physical and early-cycle features is therefore more effective than expanding input volume and model design. This principle guided the design of MetaLife by simply encoding physical context and enabling fast large-scale pretraining.

Our transfer results also suggest that adapting a pretrained model to a new battery system should not rely on a single fixed procedure. Early in cell development, when only a handful of cells have reached end of life, updating all network parameters tends to hurt generalization because the model has far too many degrees of freedom for insufficient training data. Simple but effective calibration keeps general degradation patterns from source datasets intact while correcting systematic scale shifts in the target domain. Full fine-tuning becomes more effective once additional target cells accumulate, as the network can then adapt to aging behavior without losing stability.

Several limitations point to clear directions for future work. First, when all cells in a dataset share uniform operating conditions, static metadata offer no contrast and lifetime spread is governed mainly by subtle manufacturing or cell-to-cell differences. Under such conditions, inter-cell differencing can still capture finer relative variations. Second, our benchmarks rely on standardized laboratory datasets where metadata are complete and operating conditions remain fixed. Extending MetaLife to field data from battery management systems will require handling incomplete or noisy metadata with dynamic usage profiles. Finally, although affine calibration greatly lowers target data needs, it still requires a few labeled cells and falls short of full-data training accuracy. Future work should explore incorporating richer physical descriptors to enable generalization without target labels[31,32], as well as coupling metadata conditioning with mechanistic degradation models to improve interpretability beyond numerical lifetime estimation.

# Methods

## Capacity-voltage difference feature extraction

To capture early electrochemical degradation signals consistently across heterogeneous battery systems, we extract two complementary representations from early discharge curves: the degradation spectrum $\mathcal{S}$ derived from voltage-capacity curves $V(Q)$, and the statistical prior $\mathcal{P}$ derived from capacity-voltage curves $Q(V)$. For the degradation spectrum $\mathcal{S}$, the discharge voltage curve $V_c^{(i)}(Q)$ of cell $i$ at cycle $c$ is interpolated onto a uniform grid of 200 capacity points. Taking an early reference cycle $c_{\mathrm{ref}} = 10$, the cycle voltage difference curve is defined as

$$\mathcal{S}_c^{(i)}(Q) = V_c^{(i)}(Q) - V_{c_{\text{ref}}}^{(i)}(Q) \tag{1}$$

capturing the voltage-resolved capacity shift relative to the initial state. Rather than retaining every cycle densely, target cycles are sampled sparsely at 10-cycle intervals up to the maximum observation limit ($C \in \{20,60,100\}$). Stacking $\mathcal{S}_c^{(i)}$ across the sampled cycles yields the degradation spectrum input $\mathcal{S}^{(i)}$.

For the statistical prior $\mathcal{P}$, we instead represent discharge capacity as a function of voltage, $Q_c^{(i)}(V)$ with the same procedure as $V_c^{(i)}(Q)$. Subtracting the same reference cycle gives the capacity difference curve

$$\Delta Q_c^{(i)}(V) = Q_c^{(i)}(V) - Q_{c_{\text{ref}}}^{(i)}(V) \tag{2}$$

From each $\Delta Q_c^{(i)}(V)$, we compute a compact vector of statistical descriptors $\mathcal{P}_c^{(i)}$. For instance, $\mathcal{P}_{c,\text{mean}}^{(i)} = \text{mean}\left(\Delta Q_c^{(i)}(V)\right)$. Aggregating $\mathcal{P}_c^{(i)}$ across the same sampled cycles produces the statistical prior matrix $\mathcal{P}^{(i)}$.

## Affine calibration for few-shot transfer

To adapt a pretrained MetaLife model under extreme data scarcity, we employ affine transfer with partial model adaptation. Starting from the pretrained weights, only the final two backbone encoder blocks and the metadata residual head are updated on the support cells for a fixed number of epochs determined by $k$ without early stopping, while all other parameters remain frozen.

To correct systematic scale shifts between source and target domains, raw predictions $\hat{y}_i^{\text{raw}}$ on the support cells are calibrated in log cycle life space using $u_i = \log(1 + \max(\hat{y}_i^{\text{raw}}, 0))$ and $v_i = \log(1 + y_i)$, where $y_i$ is the observed cycle life. Calibration parameters $a$ and $b$ are estimated exclusively from the $k$ support cells via ridge regression regularized toward the identity transformation:

$$(a^*, b^*) = \arg\min_{a,b} \left[ \sum_{i=1}^{k} (v_i - a u_i - b)^2 + \lambda((a-1)^2 + b^2) \right] \tag{3}$$

with $\lambda = 8$ to stabilize estimation when $k$ is small. Calibrated predictions for the target test cells are then computed as

$$\hat{y}^{\text{cal}} = \max[0, \exp(a^* \log(1 + \max(\hat{y}^{\text{raw}}, 0)) + b^*) - 1] \tag{4}$$

This procedure is performed independently for each target dataset, split, support size and cycle window, with the fixed test set strictly excluded until final evaluation.

### Evaluation Metric

MAPE is chosen to evaluate the prediction performance of comparable DL models. Given an $N$ samples group of prediction with observed cycle life $y_i$ and predicted cycle life $\hat{y}_i$, MAPE(%) is defined as

$$\text{MAPE} = \frac{1}{N} \sum_{i=1}^{N} \frac{|\hat{y}_i - y_i|}{y_i} \times 100 \tag{5}$$

## Data Availability

All datasets applied in this study are publicly available, including MICH[22], XJTU[14], TONGJI[23], SDU[24], STAN[25], RWTH[26], MATR[10] and HUST[27]. All raw data is first preprocessed with an open-source tool BatteryML[33] into a uniform data structure, and further processed according to specific aging scenarios. BatteryML-processed data can be directly downloaded from BatteryLife[34].

## Code Availability

The source code of MetaLife will be made publicly available once the paper is officially accepted.

# Acknowledgements

M. Y. acknowledges the funding support from National Key R&D Program of China (project number: 2024YFE0217500) and Guangdong Natural Science Foundation (project number: 2024A1515010031) and Hong Kong Polytechnic University (project number: P0042711, P0058378, P0058408, P0058414, P0053568, and P0048122). T. W. acknowledges the funding support from National Nature Science Foundation of Sichuan (project number: 2026JDHJ0011).

# Competing interests

The authors declare no competing interests.